\documentclass[11pt,letterpaper]{amsart}

\usepackage{amsmath,amsfonts,amsthm,amssymb,stmaryrd,bm,cite,enumerate}
\usepackage{relsize,tabls}

\theoremstyle{plain}

\numberwithin{equation}{section}

\newtheorem{thm}{Theorem}[section]

\theoremstyle{definition}

\allowdisplaybreaks  

\newcommand{\tbullet}{\mathrel{\raise .2ex\hbox{\tiny$\bullet$}}} 

\newcommand{\hscript}{\mathcal{H}}

\usepackage{mathtools}
\usepackage{mathrsfs}
\usepackage{xcolor}
\newcommand{\N}{\mathbb{N}}

\newcommand{\C}{\mathbb{C}}
\newcommand{\db}{\bar{d}}
\newcommand{\ub}{\bar{u}}
\newcommand{\sba}{\bar{s}}
\newcommand{\bb}{\bar{b}}
\newcommand{\tb}{\bar{t}}
\newcommand{\cb}{\bar{c}}

\begin{document}

\title{A Complex Geometric Algebra Theory of Quarks}

\author{Stan Gudder}
\address{Department of Mathematics, 
University of Denver, Denver, Colorado 80208}
\email{sgudder@du.edu}
\date{}
\maketitle

\begin{abstract}
    This article employs a complex geometric algebra to construct a mathematical model for composing quarks that describe basic hadrons. We begin with the 24-dimensional Hilbert space $\hscript$ whose orthonormal basis is the set of 24 quarks and antiquarks with spin $\pm \frac{1}{2}$. We then form the $2^{24}$-dimensional Hilbert geometric algebra $\mathscr{G}(\hscript)$ generated by $\hscript$. The elements of an orthonormal basis $\mathcal{B}$ of $\mathscr{G}(\hscript)$ are distinguished by the three parameters: spin, (electric) charge, and mass distribution. If $b\in \mathcal{B}$ has charge $(b)\in \N$, we call $b$ a \textit{particle}. The basis $\mathcal{B}$ has 25 grades, where grade $j$ contains $\binom{24}{j}$ elements, $j=0,1,\dots,24$. Grade 0 is the vacuum state, grade 1 consists of the quarks, the particles of grade 2 are the meson states, the particles of grade 3 are the baryon states, $\dots$, and grade 24 is the pseudo-vacuum state. We prove that grade 4 particles are precisely the products of two different mesons states and grade 5 particles are precisely the products of a baryon or antibaryon with a different meson state. The number of basic meson, baryon, and grade 4 particles are counted. We leave the detailed study of grade 5 and higher to later studies. We close with a discussion about the strong force.
\end{abstract}

\section{Introduction}
Quarks have been fairly successful for describing and classifying the elementary particles called hadrons (mainly mesons and baryons). However, if one examines the lists of the experimental properties of hadrons there appears to be confusion. For example, we find the mesons $\pi^+=u\overline{d}$, $\pi^\circ=\frac{u\overline{u}-d\overline{d}}{\sqrt{2}}$, $\omega=\frac{u\overline{u}+d\overline{d}}{\sqrt{2}}$, $\eta=\frac{u\overline{u}+d\overline{d}-2s\overline{s}}{\sqrt{6}}$, $\eta'=\frac{u\overline{u}+d\overline{d}+s\overline{s}}{\sqrt{3}}$, but we do not find $u\overline{u}$ or $d\overline{d}$. We also find puzzling baryons such as $\Delta^{+++}=uuu$, $\Delta^-=ddd$, $\Omega^-=sss$ which seem to violate the Paulic exclusion principle \cite{ber12}. We will have more to say about this in Section 6. What we need is a theory of quarks which provides a basic mathematical model for composing quarks that describe the elementary hadrons. In the present article we employ a complex geometric algebra to construct such a model.

In Section 2, we discuss complex geometric algebras. Although geometric algebras were developed about 60 years ago \cite{dor03,dor09,hes03,bar15}, the generalization to complex geometric algebras was given only recently \cite{gud25}. This generalization is needed to describe quantum mechanics which requires a complex Hilbert space. We begin with a 24-dimensional Hilbert space $\hscript$ called the \textit{quark Hilbert space}. The 24 vectors of a specific orthonormal basis for $\hscript$ are called the \textit{basic quarks} and \textit{antiquarks} with \textit{spin} $\pm \frac{1}{2}$. These vectors as well as their products are distinguished according to the three parameters: spin, (electric) charge and mass distribution. We then form the complex geometric algebra $\mathscr{G}(\hscript)$ generated by $\hscript$. The Hilbert space $\mathscr{G}(\hscript)$ has dimension $2^{24}$ and possesses an orthonormal basis $\mathcal{B}$ with $2^{24}$ vectors that are products of quarks and antiquarks. If $b\in \mathcal{B}$ has charge $(b)\in \N$, we call $b$ a \textit{particle}.

The basis $\mathcal{B}$ has 25 grades where grade $j$ contains $\binom{24}{j}=\frac{24!}{j!(24-j)!}$ elements, $j=0,1,\dots ,24$. Grade 0 is the vacuum state, grade 1 consists of the quarks, the particles of grade 2 are the meson states, the particles of grade 3 are the baryon states, $\dots$, and grade 24 is the pseudo-vacuum state. We study meson particles in Section 3, baryon particles in Section 4 and begin a study of higher grade particles in Section 5. We prove that grade 4 particles are precisely the products of two different meson states and grade 5 particles are the products of baryon or antibaryon and different meson states. The number of basic meson, baryon, and grade 4 particles are counted. Moreover, we count the number of angular momentum types for these particles. In Section 6 we discuss the strong force for quarks.

\section{Complex Geometric Algebra}
There is a considerable amount of literature on geometric algebra \cite{dor03,dor09,hes03,bar15}. However, we shall require a generalization called complex geometric algebra \cite{gud25}. Let $\mathcal{H}$ be a finite dimensional complex Hilbert space with dim$\mathcal{H}=n$ and let $l_1,l_2,\dots,l_n$ be an orthonormal basis for $\mathcal{H}$. The \textit{complex geometric algebra} $\mathscr{G}(\mathcal{H})$ over $\mathcal{H}$ is the complex, homogeneous, associative, distributive algebra containing $\mathcal{H}$ that has a basis consisting of the elements $1\in \C$, $\{l_i:i=1,2,\dots,n\}$
\begin{align*}
&\{l_il_j:i,j=1,2,\dots,n, i<j\}\\
&\{l_il_jl_k:i,j,k=1,2,\dots,n, i<j<k\}\\
&\vdotswithin{=}\\
&\{\hat{l}_1l_2\dots l_n,l_1\hat{l}_2l_3\dots l_n,\dots , l_1l_2\dots l_{n-1}\hat{l}_n\}\\
&l_1l_2\dots l_n= I
\end{align*}
where  $l_1l_2\dots \hat{l}_j \dots l_n$ means that $l_j$ is not present. There is one additional axiom for $\mathscr{G}(\mathcal{H})$, namely, if $u=\sum_{j=1}^nc_jl_j\in \mathcal{H}$, then $uu=\sum_{j=1}^nc_j^2\in \C.$\\

If $u=\sum_{j=1}^nc_jl_j\in \mathcal{H}$, we define $\Tilde{u}=\sum_{j=1}^n\overline{c}_jl_j$. It is easy to check that 
\begin{equation}
(\alpha u + \beta v)^\sim=\bar{\alpha} \Tilde{u} +\bar{\beta}\Tilde{v}
\end{equation}
for all $\alpha,\beta \in \C$. If $v=\sum_{j=1}^nd_jl_j$, we obtain
\begin{align*}
    uv+vu&=(u+v)(u+v)-uu-vv=\sum_{j=1}^n(c_j+d_j)^2-\sum_{j=1}^nc_j^2-\sum_{j=1}^nd_j\\
    &=2\sum_{j=1}^nc_jd_j=2 \langle \Tilde{u},v\rangle
\end{align*}
Hence, $\Tilde{u} \perp v$ if and only if $uv=-vu$. It follows that if $j\neq k$, then 
\begin{equation}
    \langle \Tilde{l}_j,l_k\rangle = \langle l_j,l_k \rangle =0
\end{equation}
so $l_jl_k=-l_kl_j$. Notice that $uu=\langle \Tilde{u},u \rangle$ and if $u=l_1+il_2$ we have the unusual situation that $u\neq 0$ but $uu=0$. Finally, we have that the axiom $uu=\sum_{j=1}^nc_j^2$ holds for all $u\in \mathcal{H}$ if and only if $l_jl_j=1$ and $l_jl_k=-l_kl_j$ for all $j\neq k$.

An element of the form $l_{i_1}l_{i_2}\dots l_{i_j}$, $i_{r}\neq i_s\neq 1$ is said to have \textit{grade} $j$ and grade $(1)=0$. The set of linear combinations of grade $j$ basis elements is a vector subspace of $\mathscr{G}(\mathcal{H})$ called the \textit{grade} $j$ \textit{subspace} and is denoted $\mathscr{G}(\mathcal{H})_j$. By definition, $0$ is considered to be every grade level because we want subspaces. Thus, $\mathscr{G}(\mathcal{H})_0\approx \mathscr{G}(\mathcal{H})_n\approx \C$ and $\mathscr{G}(\mathcal{H})_1=\hscript.$ We see that 
\begin{equation}
    \text{dim}\mathscr{G}(\mathcal{H})_j=\binom{n}{j}=\frac{n!}{j!(n-j)!}
\end{equation}
Hence, dim$\mathscr{G}(\hscript)_0=$ dim$\mathscr{G}(\mathcal{H})_n=1$ and by the binomial theorem we have
\begin{equation}
    \text{dim}\mathscr{G}(\mathcal{H})=\sum_{j=0}^n \text{dim}\mathscr{G}(\hscript)_j=\sum_{j=0}^n\binom{n}{j}=(1+1)^n=2^n
\end{equation} 

We now apply our previous work to define the quark geometric algebra. Let $\mathcal{H}$ be a 24 dimensional complex Hilbert space with orthonormal basis $\mathcal{B}_0=\{d_+, d_-, \bar{d}_+, \bar{d}_-, u_+, u_-, \bar{u}_+, \bar{u}_-, s_+, s_-, \bar{s}_+, \bar{s}_-, c_+, c_-, \bar{c}_+, \bar{c}_-, b_+, b_-, \bar{b}_+,$\\ $\bar{b}_-, t_+, t_-, \bar{t}_+, \bar{t}_-\}$. We call $\mathcal{H}$ the \textit{quark Hilbert} space, $d_+$ the \textit{spin}\ $\frac{1}{2}$ \textit{down quark}, $d_-$ the \textit{spin}$-\frac{1}{2}$ \textit{down quark}, $\bar{d_+}$ the \textit{spin}\ $\frac{1}{2}$ \textit{down antiquark} and $\bar{d_-}$ the \textit{spin}-$\frac{1}{2}$ \textit{down antiquark}. We have similar designations for the \textit{up quark} $u$,  the \textit{strange quark} $s$, the \textit{charmed quark} $c$, the \textit{bottom quark} $b$ and the \textit{top quark} $t$. We thus have twelve quarks and twelve antiquarks. We define the \textit{charges} 
$$\text{charge}(d_+)= \text{charge}(s_+)= \text{charge}(b_+)=-\frac{1}{3}$$
$$\text{charge}(u_+)= \text{charge}(c_+)= \text{charge}(t_+)= \frac{2}{3}$$
For the other quarks $\phi$ we define charge$(\phi_-)=$ charge$(\phi_+)$ and for the antiquarks $\bar{\phi}$ we define charge$(\bar{\phi})=-$charge$(\phi)$. Letting $d$ denote one of the down quarks, down antiquarks $d_+, d_-, \bar{d}_+, \bar{d}_-$ and similarly for $u,s,c,b,t$ we have the following mass table \cite{ber12}\\
\begin{tabular}{c|c}
     d & 4.7 MEV  \\
     \hline
     u & 2.16 MEV\\
     \hline 
     s & 93.5 MEV\\
     \hline
     c & 1.273 GEV\\
     \hline
     b & 4.183 GEV\\
     \hline
     t & 172.57 GEV
\end{tabular}\\
We use the three parameters spin, charge and mass distribution to distinguish between various combinations of quarks, antiquarks.

Let $\mathscr{G}(\mathcal{H})$ be the complex geometric algebra generated by $\mathcal{H}$. Then $\dim\mathscr{G}(\mathcal{H})=2^{24}$ and an orthonormal basis for $\mathscr{G}(\mathcal{H})$ is\\
$\mathcal{B}= \{1,\mathcal{B}_0,d_+d_-,d_+\bar{d_-}, \dots , \bar{t_+}\bar{t_-}, d_+d_-u_+,\dots , \bar{c_+}\bar{t_+}\bar{t_-}, \dots, \mathscr{I}=d_+d_-\bar{d_+}\bar{d_-}\dots \bar{t_+} \bar{t_-}\}$
We define charge $(1)=$ charge$(\mathscr{I})=0$ and if $a=\phi_1\phi_2\dots \phi_n\in \mathcal{B}$ we define $$
\text{charge}(a)=\sum_{j=1}^n \text{charge}(\phi_j)$$
If $b\in \mathcal{B}$ we call $b$ a \textit{particle} if charge$(b)\in \N$.

\section{Mesons}
A particle of the form $\phi \psi, \phi, \psi \in \mathcal{B}_0$ is called a \textit{meson} and a particle of the form $\phi \psi \chi, \phi, \psi,\chi \in \mathcal{B}_0$ is called a \textit{baryon}. If $\phi \psi$ is a meson, then 
$$ \text{charge}(\phi\psi)=\text{charge}(\phi)+\text{charge}(\psi)\in \{0,1,-1\}$$
We see that mesons are grade 2 particles with precisely the form $\phi \bar{\psi}, \phi, \psi \in \mathcal{B}_0$. We do not distinguish $\phi \bar{\psi}$ from $\bar{\psi}\phi$ because $\phi \bar{\psi}=-\bar{\psi}\phi$ so they are the same quantum state. The mesons are bosons with spin values $1,0$ or $-1$. We write
\begin{align*}
&\text{spin}(\phi_+\bar{\psi}_+)=1, \text{ spin}(\phi_-\bar{\psi}_-)=-1 \text{ and }
\text{spin}(\phi_+\bar{\psi}_-)=\text{spin}(\phi_-\bar{\psi}_+)=0
\end{align*}
Hence, spin$(\phi\bar{\psi})=$ spin$(\phi)$ + spin$(\bar{\psi})$.\\
Since $\phi_+ \bar{\psi}_-$ and $\phi_-\bar{\psi}_+$ have the same spin, charge and mass distribution, they are physically identical and we don't distinguish them. If spin$(\phi \bar{\psi})=\pm 1$ we call $\phi \bar{\psi}$ a \textit{vector meson} and if spin$(\phi \bar{\psi})=0$, we call $\phi \bar{\psi}$ a \textit{scalar meson}. The scalar mesons with charge $0$ are \\
$d_+ \db_+,u_+\ub_-,s_+\sba_-, c_+\cb_-,b_+\bb_-,t_+\tb_-,d_+\sba_-,d_+\bb_-,s_+\bb_-,u_+\cb_-, u_+\tb_-, c_+\tb_-$.\\
So there are 12 mesons of this type. The vector mesons with charge $0$ are\\
$d_+\bar{d}_+,d_-\bar{d}_-,u_+\bar{u}_+,u_-\bar{u}_-,s_+\bar{s}_+,s_-\bar{s}_-,c_+\bar{c}_+,c_-\bar{c}_-,b_+\bar{b}_+,b_-\bar{b}_-, t_+\bar{t}_+, t_-\bar{t}_-$\\
$d_+\bar{s}_+,d_-\bar{s}_-,d_+\bar{b}_+,d_-\bar{b}_-,s_+\bar{b}_+,s_-\bar{b}_-,u_+\bar{c}_+,u_-\bar{c}_-, u_+\bar{t}_+, u_-\bar{t}_-, c_+\bar{t}_+, c_-\bar{t}_-$.\\
So there are 24 mesons of this type. This gives 36 mesons with charge $0$. These all have the types:
\begin{equation}
\label{char0}
    d\bar{d},u\ub,s\sba,c\cb,b\bb,t\tb,d\sba,d\bb,s\bb,u\cb,u\tb,c\tb
\end{equation}
The scalar mesons with charge $1$ are \\
$u_+\bar{d}_-,u_+\bar{s}_-,u_+\bar{b}_-,c_+\bar{d}_-,c_+\bar{s}_-,c_+\bar{b}_-,t_+\bar{d}_-,t_+\bar{s}_-,t_+\bar{b}_-$\\
and the vector mesons with charge 1 are\\
$u_+\bar{d}_-,u_-\bar{d}_-,u_+\bar{s}_+,u_-\bar{s}_-, u_+\bar{b}_+, u_-\bar{b}_-, c_+\bar{d_+}, c_-\bar{d_-}, c_+\bar{s}_+,$ \\$ c_-\bar{s}_-,c_+\bar{b}_+,c_-\bar{b}_-,t_+\bar{d}_+,t_-\bar{d}_-,t_+\bar{s}_+, t_-\bar{s}_-,t_+\bar{b}_+,t_-\bar{b}_-$.\\
This gives 27 mesons with charge 1. These all have the types:
\begin{equation}
\label{char1}
    u\bar{d},u\bar{s},u\bar{b},c\bar{d},c\bar{s},c\bar{b},t\bar{d},t\bar{s},t\bar{b}
\end{equation}
In a similar way, there are 27 mesons with charge $-1$ which have the types:
\begin{equation}
\label{char-1}
    d\ub,s\ub,b\ub,d\cb,s\cb,b\cb,d\tb,s\tb,b\tb
\end{equation}
This give a total of 90 possible mesons that we call the \textit{basic mesons}. Thus, out of the 276 grade 2 elements only 90 are basic mesons. There are also linear combinations of these basic mesons but we do not consider them to be fundamental. If we do not include spin in our count; this is,
$$d\bar{d}=\{d_+\bar{d}_+,d_-\bar{d}_-,d_+\bar{d}_-\}$$
is considered to be a particle with three possible spins $-1,0,1$, then there are 30 mesons given by our lists \eqref{char0}, \eqref{char1}, \eqref{char-1}.

\section{Baryons}
The possible charges of a baryon are $\pm 2, \pm 1,  0$. Baryons are fermions with spins given by: spin$(\phi_+\psi_+\chi_-)=\frac{1}{2}$, spin$(\phi_-\psi_-\chi_+)=-\frac{1}{2}$, spin$(\phi_+\psi_+\chi_+)=\frac{3}{2}$, spin$(\phi_-\psi_-\chi_{-1})=-\frac{3}{2}$ and the same spins apply for antiquarks: Using shorthand notation we can write 
$$ \text{spin}(\phi \psi \chi)= \text{spin}(\phi)+ \text{spin}(\psi)+\text{spin}(\chi)$$
As with mesons, we do not distinguish baryons whose quarks are in a different order. Also, notice that baryons have the form $\phi \psi \chi$ where $\phi, \psi, \chi$ are quarks, or of the form $\bar{\phi}\bar{\psi}\bar{\chi}$ where $\bar{\phi},\bar{\psi}, \bar{\chi}$ are antiquarks. In summary, baryons are grade 3 particles. Since $\phi_+ \psi_+ \chi_-, \phi_+ \psi_-\chi_+$ and $\phi_-\psi_+\chi_+$ have the same spin, charge and mass distribution, they are physically equivalent and we do not distinguish between them. The same applies to $\phi_-\psi_-\chi_+$, $\phi_-\psi_+\chi_-$, $\phi_+\psi_-\chi_-$ and for these triples replaced by antiquarks. Moreover, elements of the form $\phi_+\phi_+\psi_-=\psi_-$ do not exist as baryons in accordance with the Pauli exclusion principle.

Baryons of the form $\phi\phi\psi$ or $\bar{\phi}\bar{\phi}\bar{\psi}$, where we don't indicate spin are said to have \textit{angular momentum type} $\frac{1}{2}$ and those of the form $\phi \psi \chi$ or $\bar{\phi}\bar{\psi}\bar{\chi}$ where $\phi\neq \psi \neq \chi$ have \textit{angular momentum type} $\frac{3}{2}$. Thus, $\phi \phi \psi$ is shorthand for the pair 
$$\{\phi_+\phi_-\psi_+, \phi_+\phi_-\psi_-\}$$
whose spins are $\pm \frac{1}{2}$ and $\phi \psi \chi$ is shorthand for the quadriplet
$$\{\phi_+\psi_+\chi_+,\phi_-\psi_-\chi_-,\phi_+\psi_+\chi_-,\phi_+\psi_-\chi_-\}$$
whose spins are $\pm \frac{3}{2}$ and $\pm \frac{1}{2}$. This also applies to $\bar{\phi} \bar{\phi}\bar{\psi}$ and $\bar{\phi}\bar{\psi}\bar{\chi}$.

The baryons with angular momentum type $\frac{1}{2}$ and charge $0$ are
\begin{align*}
    &d_+d_-u_+,d_+d_-u_-,d_+d_-c_+,d_+d_-c_-,d_+d_-t_+,d_+d_-t_-,\\
    &s_+s_-u_+,s_+s_-u_-,s_+s_-c_+,s_+s_-c_-,s_+s_-t_+,s_+s_-t_-,\\
    &b_+b_-u_+,b_+b_-u_-,b_+b_-c_+,b_+b_-c_-,b_+b_-t_+,b_+b_-t_-
\end{align*}
Thus, there are 36 baryons with angular momentum type $\frac{1}{2}$ and charge 0. The baryons with angular momentum type $\frac{1}{2}$ and charge 2 are
\begin{align*}
    &u_+u_-c_+,u_+u_-c_-,u_+u_-t_+,u_+u_-t_-,u_+c_+c_-\\
    &u_-c_+c_-,u_+t_+t_-,u_-t_+t_-,c_+t_+t_-,c_-t_+t_-
\end{align*}
and those with charge $-2$ are $\bar{u}_+\ub_-\cb_+,\dots \cb_-\tb_+\tb_-$. Thus, there are 20 baryons with angular momentum type $\frac{1}{2}$ and charge $\pm 2$. The baryons with angular momentum type $\frac{1}{2}$ and charge $1$ are
\begin{align*}
    &u_+u_-d_+,u_+u_-d_-,u_+u_-s_+,u_+u_-s_-,u_+u_-b_+,u_+u_-b_-,\\
    &c_+c_-d_+,c_+c_-d_-,c_+c_-s_+,c_+c_-s_-,c_+c_-b_+,c_+c_-b_-,\\
    &t_+t_-d_+,t_+t_-d_-,t_+t_-s_+,t_+t_-s_-,t_+t_-b_+,t_+t_-b_-
\end{align*}
and those with charge $-1$ are $\ub_+\ub_-\db_+,\dots, \tb_+\tb_-\bb_-$. Thus, there are 36 baryons with angular momentum type $\frac{1}{2}$ and charge $\pm -1$. The baryons with angular momentum type $\frac{3}{2}$ and charge $0$ are
\begin{align*}
    &d_+u_+s_+,d_-u_-s_-,d_+u_+s_-,d_+u_-s_-,d_+s_+c_+,d_-s_-c_-,\\
    &d_+s_+c_-,d_+s_-c_-,d_+s_+t_+,d_-s_-t_-,d_+s_+t_-,d_+s_-t_-,\\
    &u_+s_+b_+,u_-s_-b_-,u_+s_+b_-,u_+s_-b_-,s_+c_+b_+,s_-c_-b_-,\\
    &s_+c_+b_-,s_+c_-b_-,s_+b_+t_+,s_-b_-t_-,s_+b_+t_-,s_+b_-t_-
\end{align*}
We also have the baryons of the form $\db_+\ub_+\sba_+,\dots, \sba_+\bb_-\tb_-$. Thus, there are 48 baryons with angular momentum type $\frac{3}{2}$ and charge $0$. The baryons with angular momentum type $\frac{3}{2}$ and charge $2$ are
$$u_+c_+t_+,u_-c_-t_-,u_+c_+t_-,u_+c_-t_-$$
and those of charge $-2$ are
$$\ub_+\cb_+\tb_+, \ub_-\cb_-\tb_-, \ub_+\cb_+\tb_-, \ub_+\cb_-\tb_-$$
Thus, there are 8 baryons with angular momentum of type $\frac{3}{2}$ and charge $\pm 2$. The baryons with angular momentum type $\frac{3}{2}$ and charge $1$ are
$$\db_+\sba_+\bb_+, \db_-\sba_-\bb_-,\db_+\sba_+\bb_-,\db_+\sba_-\bb_-$$
and those of charge $-1$ are
$$d_+s_+b_+,d_-s_-b_-,d_+s_+b_-,d_+s_-b_-$$
This gives 8 baryons with angular momentum type $\frac{3}{2}$ and charge $\pm 2$. The baryons with angular momentum type $\frac{3}{2}$ and charge $1$ are
$$ \db_+\sba_+\bb_+,\db_-\sba_-\bb_-,\db_+\sba_+\bb_-,\db_+\sba_-\bb_-$$
and those of charge $-1$ are
$$ \db_+\sba_+\bb_+,\db_-\sba_-\bb_-,\db_+\sba_+\bb_-,\db_+\sba_-\bb_-$$
This gives 8 baryons with angular momentum type $\frac{3}{2}$ and charge $\pm 1$. We conclude that there are 92 angular momentum type $\frac{1}{2}$ baryons and 64 angular momentum type $\frac{3}{2}$ baryons giving a total of 156 basic baryons.

The most important baryons are the \textit{proton} given by $p=uud$ and \textit{neutron} given by $n=ddu$. That is, $p_+=u_+u_-d_+$ has spin $\frac{1}{2}$, $p_-=u_+u_-d_-$ has spin $-\frac{1}{2}$, $n_+=d_+d_-u_+$ has spin $\frac{1}{2}$ and $n_-=d_+d_-u_-$ has spin $-\frac{1}{2}$. In our count of 156 basic baryons we have included the spin of the particles. For example, we have $p_+$ and $p_-$. If we do not include the spin, then we consider $p=\{p_+,p_-\}$ as a single particle with two different possible spins $\frac{1}{2}$ and $-\frac{1}{2}$. The proton is a particle with angular momentum type $\frac{1}{2}$. On the other hand, consider a baryon with angular momentum type $\frac{3}{2}$ such as $dus$. Then if we do not include spin, we can consider
$$dsu=\{d_+s_+u_+,d_-s_-u_-,d_+u_+s_-,d_+u_-s_-\}$$
as a single particle with four possible spins, $\frac{3}{2}, -\frac{3}{2}, \frac{1}{2}, -\frac{1}{2}$. When spin is not counted, the number of baryons becomes $\frac{92}{2}+\frac{64}{4}=62$. We can then list the basic baryons as
\begin{align*}
    &ddu,ddc,ddt,ssu,ssc,sst,bbu,bbc,bbt,uuc\\
    &uut,ucc,utt,ctt,uud,uus,uub,ccd,ccs,ccb\\
    &ttd,tts,ttb,dus,dsc,dst,usb,scb,sbt,uct,dsb
\end{align*}
and their antiparticles $\db \db \ub, \db \db \cb, \dots , \db \sba \bb$. Notice that this does indeed give 62 particles. 

\section{Grade Four Particles}
Recall that quarks are grade 1 particles, mesons are grade 2 particles and baryons are grade 3 particles. Experimentalists have recently discovered grade 4 and grade 5 particles \cite{mui03}. In this section we discuss grade 4 particles in detail. In particular, we show that grade 4 particles are precisely the product of two different mesons and count the number of grade 4 particles. When we say that two mesons $\phi_1\bar{\psi}_1, \phi_2 \bar{\psi}_2$ are different, we mean $\phi_1\neq \phi_2$ and $\psi_1\neq \psi_2$.

\begin{thm}
\label{g4m2}
    A particle has grade 4 if and only if it is the product of two different mesons.
\end{thm}
\begin{proof}
    Suppose $\alpha$ is a product of two different mesons. Since all mesons have the form $\phi \bar{\psi}$ where $\phi$ and $\psi$ are quarks with charge$(\phi \bar{\psi})=1,-1$ or $0$ we can write $\alpha=\phi\bar{\psi}\chi\bar{\beta}$. We then have 
    $$\text{charge}(\alpha)=\text{charge}(\phi\bar{\psi})+\text{charge}(\chi\bar{\beta})=2,-2,1,-1, \text{or } 0$$
    Hence, charge$(\alpha)\in \N$ so $\alpha$ is a grade 4 particle. Conversely, suppose $\alpha$ is a grade 4 particle. We then have $\alpha=\phi \psi \bar{\chi} \bar{\beta}$ where $\phi,\psi,\chi,\beta$ are all quarks or antiquarks. Hence,
    $$\text{charge}(\phi)+\text{charge}(\psi)+\text{charge}(\chi)+\text{charge}(\beta)=\text{charge}(\alpha)=\pm 2, \pm 1,\text{or }0$$
    If charge$(\alpha)=2$ then we must have a distribution of charges $\frac{2}{3},\frac{2}{3},\frac{1}{3},\frac{1}{3}$ which gives $\alpha=\phi\psi\bar{\chi}\bar{\beta}$ where $\phi,\psi=u,c$ or $t$ and $\chi,\beta=d,s$ or $b$. Hence, $\alpha=\phi\bar{\chi}\psi\bar{\beta}$ where
    $$\text{charge}(\phi\bar{\chi})=\text{charge}(\psi \bar{\beta})=1$$
    so $\alpha=\phi\bar{\chi}\psi\bar{\beta}$ is a product of two different mesons. Similarly, if charge$(\alpha)=-2$ then we get a distribution of charges $-\frac{2}{3},-\frac{2}{3},-\frac{1}{3},-\frac{1}{3}$ so we again obtain a product of two different mesons. Suppose we have charge$(\alpha)=1$. Then we obtain a distribution of charges $\frac{2}{3},\frac{1}{3},\frac{1}{3},-\frac{1}{3}$ so we have $\alpha=\phi \psi \bar{\chi} \bar{\beta}$ where $\phi=u,c$ or $t$, $\psi=d,s$ or $b$ and $\chi, \beta=d,s$ or $b$. Thus, $\alpha=\phi \bar{\chi} \psi \bar{\beta}$ is a product of two different mesons with
    $$\text{charge}(\alpha)=\text{charge}(\phi\bar{\chi})+\text{charge}(\psi\bar{\beta})=1$$
    Similarly, if we get a charge of $-1$ we must have a distribution of charges $-\frac{2}{3},-\frac{1}{3},-\frac{1}{3},\frac{1}{3}$ so we again obtain a product of two different mesons $\alpha=\chi \bar{\phi} \psi \bar{\beta}$. Finally, if we have charge$(\alpha)=0$, then we obtain one of the charge distributions
    $$\frac{1}{3},-\frac{1}{3},\frac{1}{3},-\frac{1}{3} \text{ or } \frac{2}{3},-\frac{2}{3},\frac{2}{3},-\frac{2}{3} \text{ or }\frac{2}{3},-\frac{2}{3},\frac{1}{3},-\frac{1}{3}$$
    In the first case, we have $\alpha=\phi\bar{\chi}\psi\bar{\beta}$ where $\phi,\psi,\chi,\beta \in \{d,s,b\}$, in the second case we have $\alpha=\phi\bar{\chi}\psi\bar{\beta}$ where $\phi,\psi,\chi,\beta \in \{u,c,t\}$ and in the third case we have $\alpha =\phi \bar{\chi}\psi \bar{\beta}$ where $\phi,\chi \in \{u,c,t\}, \psi,\beta \in \{d,s,b\}$.
\end{proof}

A simple example of theorem \ref{g4m2} is the grade 4 particle $\alpha=d_+\db_+d_-\db_-$ that has charge $0$ and angular momentum $0$. As before, we use the notation
$$\alpha=dd\db\db=\{d_+d_-\db_+\db_-\}$$
The following grade 4 particles have charge $0$, angular momentum $0$:
\begin{equation}
    dd\db\db,uu\ub\ub,ss\sba\sba,cc\cb\cb,bb\bb\bb,tt\tb\tb
\end{equation}
We see that
$$d\db u\ub = du\db\ub =\{d_+u_+\db_+\ub_+,d_-u_-\db_-\ub_-,d_+u_-\db_+\ub_-,d_+u_+\db_+\ub_-,d_-u_-\db_+\ub_-\}$$
has charge 0, angular momentum 2. In this way, the following grade 4 particle types have charge 0, angular momentum 2:
\begin{equation}
    du\db\ub,ds\db\sba,dc\db\cb,db\db\bb,dt\db\tb,us\ub\sba,uc\ub\cb,\ \\
    ub\ub\bb,ut\ub\tb,sc\sba\cb,sb\sba\bb,st\sba\tb,cb\cb\bb, ct\cb\tb, bt\bb\tb
\end{equation}
We have that 
$$ud\db\db=\{u_+d_+\db_+\db_-,u_-d_-\db_-\db_+,u_+d_-\db_+\db_-\}$$
has charge 1 and angular momentum 1. Thus, the following grade 4 particle types have charge 1 and angular momentum 1:
\begin{equation}
   ud\db\db,cd\db\db,td\db\db,us\sba \sba,cs\sba\sba,ts\sba\sba,ub\bb\bb,cb\bb\bb,tb\bb\bb 
\end{equation}
In a similar way, we have the charge $-1$ grade 4 particle types with angular momentum 1 given by:
\begin{equation}
   dd\db\ub,dd\db\cb,dd\db\tb, ss\sba\ub,ss\sba\cb,ss\sba\tb,bb\bb\ub,bb\bb\cb,bb\bb\tb 
\end{equation}
The set of charge 2 angular momentum 0 grade 4 particles is:
\begin{equation}
    uu\db\db, uu\sba\sba, uu\bb\bb,cc\db\db,cc\sba\sba, cc\bb\bb,tt\db\db,tt\sba\sba,tt\bb\bb
\end{equation}
A charge 2 angular momentum 1 grade 4 particle type is
$$uc\db\db =\{u_+c_+\db_+\db_-,u_-c_-\db_+\db_-,u_+c_-\db_+\db_-\}$$
\\
Hence, the set of types of charge 2 angular momentum 1 grade 4 particles is:
\begin{equation}
    uc\db\db,ut\db\db,ct\db\db,uc\sba\sba,ut\sba\sba,ct\sba\sba,uc\bb\bb,ut\bb\bb,ct\bb\bb
\end{equation}
A charge 2 angular momentum 2 grade 4 particle type is:
$$uc\db\sba = \{u_+c_+\db_+\sba_+, u_-c_-\db_-\sba_-,u_+c_+\db_+\sba_-,u_-c_-\db_+\sba_-,u_+c_-\db_+\sba_-\}$$
\\ \
Hence, the set of types for charge 2 angular momentum 2 grade 4 particle is:
\begin{equation}
uc\db\sba,uc\db\bb,uc\sba\bb,ut\db\sba,ut\db\bb,ut\sba\bb,ct\db\sba,ct\db\bb,ct\sba\bb
\end{equation}
Finally, in a similar way the set of types for charge $-2$ angular momentum 2 grade 4 particles is:
\begin{equation}
    ds\ub\cb,db\ub\cb,sb\ub\cb,ds\ub\tb,db\ub\tb,sb\ub\tb,ds\cb\tb,db\cb\tb,sb\cb\tb
\end{equation}

The total number of grade 4 particle types is the sum of the elements in (5.1),(5.2),\dots, (5.8). This gives $6+16+6\cdot 9=76$ particle types. The total number of individual grade 4 particles becomes 
$$6+16\cdot 5 +9 \cdot 3 + 9\cdot 3 +9 + 9\cdot 3 + 9\cdot 5 +9 \cdot 5=266$$

A meson and baryon (or antibaryon) are \textit{different} if they have no quarks or antiquarks in common. For example, $d_+\db_+$ and $d_+d_-u_+$ are not different because they have the quark $d_+$ in common. Similarly, $d_+\db_+$ and $\db_+\db_-\ub_+$ are not different because they have the antiquark $\db_+$ in common. If the meson $\phi \bar{\psi}$ and the baryon or antibaryon $\alpha \beta \gamma$ are different, then their product $\phi \bar{\psi}\alpha \beta \gamma$ is a grade 5 particle because
$$ \text{charge}(\phi\bar{\psi}\alpha\beta\gamma)= \text{charge}(\phi\bar{\psi})+\text{charge}(\alpha\beta\gamma)\in \N$$
Conversely, as in the proof of Theorem 5.1, if $\delta$ is a grade 5 particle, then $\delta=\phi\bar{\psi}\alpha\beta\gamma$ where $\phi, \psi, \alpha, \beta, \gamma$ are all quarks or antiquarks. Moreover, as in the proof of Theorem 5.1, we have that $\phi \bar{\psi}$ is a meson and $\alpha\beta\gamma$ is a baryon or antibaryon. For example, if charge$(\delta)=3$, then we have the charge distribution $\frac{2}{3},\frac{1}{3},\frac{2}{3},\frac{2}{3},\frac{2}{3}$ so charge$(\phi\bar{\psi})=1$ and charge$(\alpha\beta\gamma)=2$. Hence, $\phi \bar{\psi}$ is a meson and $\alpha \beta \gamma$ is a baryon. For instance, we could have $\phi\bar{\psi}=u_+\db_+$ and $\alpha\beta\gamma=u_-c_-c_+$. We thus have the following counterpart to Theorem 5.1

\begin{thm}
    A particle has grade 5 if and only if it is the product of a meson and a different baryon or antibaryon.
\end{thm}
It is not clear whether similar results hold for higher grades and we leave this for later investigation.

We could list all the grade 5 particles but this would be tedious because of their numbers. We leave this for future research. Notice that there is a limit to the number of grades. At grade 24 we have a pseudo-vacuum $\mathscr{I}$. At grade 23 we have the 24 pseudo-quarks.
At grades 22 and 21 we have the pseudo-mesons and the pseudo-baryons which are similar to the mesons and baryons.

\section{The Strong Force}
The author's concern about conflicts with the Pauli exclusion principle have been overcome by the introduction of the \textit{color force} (\textit{strong force}) which adds another parameter called color, that can be red, green or blue, for distinguishing between particles. If we endow a quark with one of the colors red $(r)$, green $(g)$ or blue $(b)$ then we replace our quark basis $\mathcal{B}_0$ with a basis $\mathcal{B}_0'$ that has 72 elements:
$$\mathcal{B}_0'=\{d_\pm^r,d_\pm^g,d_\pm^b, \dots , \overline{t_\pm^r},\overline{t_\pm^g},\overline{t_\pm^b}\}$$
The corresponding geometric algebra $\mathscr{G}(\mathcal{B}_0')$ has dimension $2^{72}$.

We now define what we mean by a particle in this bigger geometric algebra $\mathscr{G}(\mathcal{B}_0')$. Roughly speaking, a particle is what we originally called a particle of $\mathscr{G}(\mathcal{B}_0')$ except that it has the color \textit{white}. We call the color of a quark $\phi_\pm^r$ red, $\phi_\pm^g$ green, $\phi_\pm^b$ blue and an antiquark $\overline{\phi_\pm^r},\overline{\phi_\pm^g},\overline{\phi_\pm^b}$ color antired, antigreen and antiblue, respectively. A meson has the form $\phi_\pm^x\overline{\psi_\pm^x}$ where $x,y=r,g,b$. Since a color mixed with its anticolor gives white, these mesons are white so are particles. An element of the form $\phi_\pm^x\overline{\psi_\pm^y}$ where $x\neq y$ is not white so is not a meson. Since a mixture of the colors $x$, anti$-x$ is white we cannot distinguish $\phi_\pm^x\overline{\psi_\pm^x}$ from $\phi_\pm^y\overline{\psi_\pm^y}$, $x,y=r,g,b$. We thus identify these mesons so the mesons in $\mathcal{B}_0'$ are the same as the mesons in $\mathcal{B}_0$.

In order for a grade 3 particle in $\mathcal{B}_0'$ to be white it must have a mixture of all three colors $r,g,b$ so it has the form $\alpha=\phi_\pm^x\psi_\pm^y\chi_\pm^z$ or $\beta=\overline{\phi_\pm^x}\overline{\psi_\pm^y}\overline{\chi_\pm^z}$ where $x\neq y\neq z$. If $\phi, \psi, \chi$ are not the same, we can identify $\alpha$ with the previous baryon $\phi_\pm\psi_\pm\chi_\pm$ and $\beta$ with the precious antibaryon $\overline{\phi_\pm}\overline{\psi_\pm}\overline{\chi_\pm}$. The main difference is that we now have new baryons and antibaryons. These are 
$$d_\pm^xd_\pm^yd_\pm^z,u_\pm^xu_\pm^yu_\pm^z,s_\pm^xs_\pm^ys_\pm^z, c_\pm^xc_\pm^yc_\pm^z,b_\pm^xb_\pm^yb_\pm^z,t_\pm^xt_\pm^yt_\pm^z$$ 
and their corresponding antibaryons where $x\neq y \neq z$. In summary, the baryons and antibaryons are the same as for $\mathcal{B}_0$ except we have the new ones:
$$ddd=\{d_+^rd_+^gd_+^b, d_-^rd_-^gd_-^b,d_+^rd_+^gd_-^b,d_+^rd_-^gd_-^b\}$$
and similarly for $uuu,sss,ccc,bbb,ttt,\db\db\db,\ub\ub\ub,\sba\sba\sba,\cb\cb\cb,\bb\bb\bb,\tb\tb\tb$.
This gives 24 new baryons and 24 new antibaryons giving a total of $156+48=204$ baryon, antibaryons and $62+12=74$ baryon, antibaryon types.

As with mesons, we can consider the grade 4 particles of $\mathcal{B}_0'$ to be the same as in $\mathcal{B}_0$. The grade 5 particles of $\mathcal{B}_0'$ are the same as those in $\mathcal{B}_0$ except for new ones of the form
$$ddd\phi\bar{\psi},uuu\phi\bar{\psi},\dots,\tb\tb\tb\phi\bar{\psi}$$
Thus, in general, the even grades in $\mathcal{B}_0'$ are the same as in $\mathcal{B}_0$ and the odd grades in $\mathcal{B}_0'$ have additional particles than $\mathcal{B}_0$.

\end{document}